\documentclass[aps,prd,preprint,titlepage,amsmath,amssymb,eqsecnum,nofootinbib]{revtex4-2}
\usepackage{mathtools,graphicx,microtype}

\usepackage{iftex}
\ifPDFTeX
    \pdfoutput=1\relax
    \usepackage{lmodern}
\fi

\usepackage[dvipsnames]{xcolor}
\usepackage[
    unicode,
    breaklinks=true,
    colorlinks=true,
    urlcolor=blue,
    citecolor=blue,
    linkcolor=blue,
    linktocpage=true
]{hyperref}

\usepackage{bm}
\usepackage{mathrsfs}
\usepackage{physics}
\usepackage{tikz}
\usepackage{enumitem}

\usepackage{pgffor}
\foreach \x in {A,B,...,Z,a,b,...,z}{
    \expandafter\xdef\csname cal\x\endcsname{\noexpand\mathcal{\x}}
    \expandafter\xdef\csname scr\x\endcsname{\noexpand\mathscr{\x}}
    \expandafter\xdef\csname bb\x\endcsname{\noexpand\mathbb{\x}}
    \expandafter\xdef\csname rm\x\endcsname{\noexpand\mathrm{\x}}
    \expandafter\xdef\csname it\x\endcsname{\noexpand\mathit{\x}}
    \expandafter\xdef\csname bf\x\endcsname{\noexpand\mathbf{\x}}
    \expandafter\xdef\csname sf\x\endcsname{\noexpand\mathsf{\x}}
    \expandafter\xdef\csname tt\x\endcsname{\noexpand\mathtt{\x}}
    \expandafter\xdef\csname fr\x\endcsname{\noexpand\mathfrak{\x}}
    \expandafter\xdef\csname bm\x\endcsname{\noexpand\bm{\x}}
}

\providecommand{\ii}{\mathrm i}
\DeclareMathOperator{\Pf}{Pf}

\graphicspath{{fig/}{figures/}}

\hypersetup{pdftitle={Two-interval von Neumann mutual information in the XX chain via Pfaffian resummation},pdfauthor={Kenya Tasuki}}

\begin{document}

\preprint{}

\title{Two-interval von Neumann mutual information in the XX chain\texorpdfstring{\\}{ }via Pfaffian resummation}

\author{Kenya Tasuki}
\email{kenya.tasuki@yukawa.kyoto-u.ac.jp}
\affiliation{
    Center for Gravitational Physics and Quantum Information,\\
    Yukawa Institute for Theoretical Physics, Kyoto University,\\
    Kitashirakawa Oiwakecho, Sakyo-ku, Kyoto 606-8502, Japan
}

\date{\today}

\begin{abstract}
We compute the von Neumann mutual information of two disjoint intervals in the compact boson conformal field theory describing the critical XX spin chain.
In the Coulomb gas representation of the R\'enyi scaling function for integer replica index $n\geq2$, the sites available to positive and negative charges alternate around a circle.
With a fugacity $\lambda$ per neutral pair, each configuration with $r$ charges of each sign contributes $\lambda^r$ times the absolute value of an $r\times r$ Cauchy minor.
Once row and column phases are removed, the cyclic order of the sites fixes the signs of the minors, allowing us to sum their weighted absolute values as the Pfaffian of a single $2n\times2n$ matrix.
An antiperiodic Fourier transformation reduces this Pfaffian to a finite product for arbitrary cross ratio and fugacity.
For $\lambda>0$, the product normalized by $(1+\lambda)^n$ admits a unique analytic continuation in $n$ under a growth bound in the right half-plane.
We express its logarithmic derivative at $n=1$ as a single real integral.
At unit fugacity, this integral gives the amount by which the spin mutual information exceeds that of the massless Dirac fermion.
\end{abstract}

\maketitle

\section{Introduction}\label{sec:intro}
In a two-dimensional conformal field theory (CFT), the ground-state entanglement entropy of a single interval on the infinite line grows logarithmically with its length.
The coefficient of the logarithm is $c/3$, where $c$ is the central charge~\cite{Holzhey:1994we,Calabrese:2004eu}.
For two disjoint intervals, the R\'enyi mutual information also depends on the operator content of the CFT.
The moments of the reduced density matrix of the union are four-point functions of twist fields inserted at the endpoints~\cite{Calabrese:2009ez}.
Writing $x$ for the cross ratio of the endpoints, we obtain the scaling function by dividing out the two single-interval moments and a universal power of $1-x$~\cite{Calabrese:2010he}.
For the compact boson, this function is sensitive to the compactification radius~\cite{Furukawa:2008uk,Alba:2011fu}.

The continuum limit of the half-filled XX spin chain is the compact boson CFT at its free-fermion radius~\cite{Fagotti:2010yr,Coser:2015dvp}.
For a single interval, the fermion two-point function restricted to that interval determines the entire spin entanglement spectrum~\cite{Peschel:2002yqj,Jin:2003lzd}.
For two disjoint intervals, the Jordan--Wigner transformation leaves a string across the gap for operators that are odd under fermion parity on each interval~\cite{2010EL.....8940001I,Fagotti:2010yr}.
In the continuum, the spin and fermion mutual informations differ by a universal function of the cross ratio~\cite{Coser:2015dvp,Headrick:2012fk,Cordova:2026fwt}.

The replica surface changes with the R\'enyi index $n$, complicating the von Neumann limit.
For integer $n\geq2$, the two-interval surface has genus $n-1$~\cite{Calabrese:2009ez}.
The compact-boson scaling function is a ratio of Riemann theta functions built from an $(n-1)\times(n-1)$ period matrix.
Previous approaches to the $n\to1$ limit include conformal block expansions~\cite{Rajabpour:2011pt,Ruggiero:2018hyl} and reconstruction from integer moments~\cite{DeNobili:2015dla,DHoker:2020bcv,Raj:2026ewi}.
At the XX radius we can replace the theta functions by a finite product for arbitrary cross ratio.

At this radius the compact boson is equivalent to a massless Dirac fermion with gauged fermion parity.
The scaling function can therefore be written as a sum over spin structures~\cite{Coser:2015dvp,Shachar:2026mjv}.
Reference~\cite{Grava:2021yjp} expressed this sum as the partition function of a Coulomb gas on a circle with two interlaced $n$-site sublattices whose relative displacement encodes the cross ratio.
In this gas the weight of a configuration with $r$ charges of each sign is the absolute value of an $r\times r$ Cauchy minor.
The row and column sets can be chosen independently, giving $\binom{2n}{n}$ terms in all.

For a shift of half a sublattice spacing, Ref.~\cite{Khasseh:2026dln} gives a Pfaffian representation with a pair fugacity and a product formula for even $n$.
We sum the minors for any relative shift and every positive integer $n$, assigning a fugacity $\lambda$ to each neutral pair.
After the row and column phases are removed, the cyclic order of the sites fixes the sign of each Cauchy minor.
We use the signs to express the sum of absolute minors as a single $2n\times2n$ Pfaffian (Sec.~\ref{sec:observable}).
An antiperiodic Fourier transform gives a finite product for the generating polynomial in $\lambda$ (Sec.~\ref{sec:product}).
Its coefficient of $\lambda^r$ is the total weight of configurations with $r$ pairs.

For fixed $\lambda>0$, we divide the product by $(1+\lambda)^n$ and prove that a growth bound fixes its analytic continuation in $n$ (Sec.~\ref{sec:continuation}).
At $\lambda=1$, the logarithmic derivative at $n=1$ gives the spin correction to the mutual information of the massless Dirac fermion (Sec.~\ref{sec:spin}).

\emph{Note added.}
While preparing this draft, we became aware of Ref.~\cite{Cordova:2026fwt}, which independently obtained the two-interval R\'enyi scaling function and the von Neumann mutual information at the XX radius.
Section~\ref{sec:discussion} compares the two derivations.

\section{Coulomb gas and Pfaffian resummation}\label{sec:observable}
\subsection{Spin moments and the scaling function}
Consider two intervals $A=(x_1,x_2)$ and $B=(x_3,x_4)$ with $x_1<x_2<x_3<x_4$ in the ground state of the half-filled XX chain.
On the line let $d(u,v)=|u-v|$.
On a circle of circumference $L$, choose $x_4<x_1+L$ and use the chord distance $d(u,v)=(L/\pi)|\sin[\pi(u-v)/L]|$.
The cross ratio is
\begin{equation}
    x = \frac{d(x_1,x_2)d(x_3,x_4)}{d(x_1,x_3)d(x_2,x_4)}, \qquad 0<x<1.
    \label{eq:cross_ratio}
\end{equation}

Let $\rho_X$ be the reduced density matrix of the spins in subsystem $X$.
At fixed cross ratio and integer $n\geq2$, the ratio of moments approaches its CFT value as all lengths become large compared with the lattice spacing~\cite{Calabrese:2009ez},
\begin{equation}
    \frac{\Tr \rho_{A \cup B}^n}{(\Tr \rho_A^n) \, (\Tr \rho_B^n)}
    \longrightarrow \calR_n(x) = (1-x)^{-\frac{c}{6}(n-1/n)} \calF_n(x).
    \label{eq:ratio}
\end{equation}
The normalization gives $\lim_{x\searrow0}\calF_n(x)=1$, and unit trace implies $\calF_1(x)=1$.

We use the radius parameter $\eta$ of Ref.~\cite{Calabrese:2009ez}, with the self-dual point at $\eta=1$.
The XX chain has $c=1$ and $\eta=2$, or equivalently $\eta=1/2$ by duality~\cite{Fagotti:2010yr,Coser:2015dvp}.
For the massless Dirac vacuum, the usual fermion partial trace selects the spin structure with zero characteristic in the standard two-interval basis, leaving only the geometric factor in Eq.~\eqref{eq:ratio}~\cite{Casini:2005rm,Headrick:2012fk,Coser:2015dvp}.

On a finite lattice we use natural logarithms and define
\begin{align}
    S(X) &= -\Tr\rho_X\log\rho_X, \nonumber\\
    I(A:B) &= S(A)+S(B)-S(A\cup B) = \left. \partial_n \log\frac{\Tr\rho_{A\cup B}^n}{(\Tr\rho_A^n) \, (\Tr\rho_B^n)} \right|_{n=1}.
    \label{eq:finite}
\end{align}
In the continuum the R\'enyi mutual information is $I_n(A:B)=\log\calR_n(x)/(n-1)$.
At the XX radius the spin contribution beyond the Dirac result is therefore $\log\calF_n(x)/(n-1)$~\cite{Shachar:2026mjv}.

To evaluate the logarithmic derivative at $n=1$, we start from the compact-boson scaling function at integer $n\geq2$~\cite{Calabrese:2009ez},
\begin{align}
    \calF_n(x) &= \frac{\Theta(0|\eta\Gamma) \Theta(0|\Gamma/\eta)}{\Theta(0|\Gamma)^2}, \qquad
    \Theta(0|\Gamma) = \sum_{m\in\bbZ^{n-1}} e^{\pi\ii m^{\mathsf T} \Gamma m},
    \label{eq:theta}\\
    \Gamma_{rs} &= \frac{2\ii}{n} \sum_{k=1}^{n-1} \sin(\pi k/n) \frac{{}_2F_1(k/n,1-k/n;1;1-x)}{{}_2F_1(k/n,1-k/n;1;x)} \cos\left(\frac{2\pi k(r-s)}n\right). \nonumber
\end{align}
Here $\Gamma$ is the period matrix of the two-interval replica surface, with $1\leq r,s<n$.
At $\eta=2$ the theta quotient is a normalized sum over spin structures~\cite{Coser:2015dvp,Shachar:2026mjv}.
We use the Coulomb gas representation of this sum derived in Ref.~\cite{Grava:2021yjp}.

\subsection{From Cauchy minors to a Pfaffian}
The branch points $w_j^\pm$ of the hyperelliptic replica curve form two interlaced sublattices on the unit circle~\cite{Grava:2021yjp}.
Writing $\delta=2\arccos\sqrt{x}$ for the phase of $(w_j^+)^n$, we have
\begin{equation}
    w_j^\pm=e^{\ii(2\pi j\pm\delta)/n},\qquad
    U_{ab}=\frac{t_n}{w_a^--w_b^+},\qquad
    t_n=\frac{2\sin\delta}{n},
    \label{eq:points}
\end{equation}
where $a,b,j=0,\ldots,n-1$.
Since $0<\delta<\pi$, the angular gaps alternate between $2\delta/n$ and $2(\pi-\delta)/n$.
The sites available to the two species alternate around the circle, but successive occupied sites can carry the same charge.

Let $\bm{i}$ and $\bm{j}$ be the increasing multi-indices of occupied sites on the minus and plus sublattices, respectively.
At the XX radius, the weight of the $r$-pair sector is a sum of absolute Cauchy minors of order $r$~\cite{Grava:2021yjp}.
All sectors share the normalization factor $2^{-n}$.
Assigning a fugacity $\lambda$ to each neutral pair gives
\begin{equation}
    G_n(\lambda,x) = \sum_{r=0}^n \lambda^r \calF_{n,r}(x), \qquad
    \calF_{n,r}(x) = \sum_{|\bm{i}|=|\bm{j}|=r} | \det U_{\bm{i},\bm{j}}|, \qquad
    \calF_n(x)=2^{-n}G_n(1,x).
    \label{eq:minors}
\end{equation}
The empty minor equals one, and the row and column sets are chosen independently.\footnote{%
    The negativity calculation in Ref.~\cite{Cordova:2026nlt} involves only principal Cauchy minors.
    In the gas of Ref.~\cite{Forrester:1986py}, the occupied charges must alternate.
}
Factoring $t_n$ out of each row of an $r\times r$ minor gives the geometric weight $t_n^r$ of Ref.~\cite{Grava:2021yjp}.
The geometry fixes $t_n=4\sqrt{x(1-x)}/n$ at a given replica number, so varying $\lambda$ changes the sector weights without changing $x$ or $n$.

We order the points as $w=(w_0^-,w_0^+,\ldots,w_{n-1}^-,w_{n-1}^+)$, with even indices for minus sites and odd indices for plus sites, starting at zero.
Define two $2n\times2n$ antisymmetric matrices $J$ and $K$.
For $0\leq i<j<2n$, set $J_{ij}=1$ and take $K_{ij}=t_n/|w_i-w_j|$ for opposite species and zero otherwise.
The generating function is a single Pfaffian,
\begin{equation}
    G_n(\lambda,x) = \sum_{|S| \in 2 \bbZ} \lambda^{|S|/2} \Pf K_S = \Pf(J+\lambda K),
    \label{eq:pf}
\end{equation}
where $S$ runs over all subsets of $\{0,\ldots,2n-1\}$ of even size and $K_S$ is the corresponding principal submatrix, with $\Pf K_\emptyset=1$.
The second equality uses the expansion in principal Pfaffians of Ref.~\cite{Lieb_1968}.
This $2n\times2n$ representation holds for every shift $0<\delta<\pi$ and every integer $n\geq1$.

Since $K$ couples only opposite species, $\Pf K_S$ vanishes unless $S$ contains equal numbers of the two species.
For a balanced subset, we group the two species and remove the row and column phases of the Cauchy matrix.
The signs from the permutation and the block Pfaffian cancel the sign of the resulting real determinant, giving $\Pf K_S=|\det U_{\bm{i},\bm{j}}|$.
The shuffle in the principal Pfaffian expansion also has positive sign on every balanced subset.
Indeed, a balanced subset of size $2r$ contains exactly $r$ odd indices, as does the initial segment $\{0,\ldots,2r-1\}$.
Together with $\Pf J_{S^c}=1$, this proves Eq.~\eqref{eq:pf}.
Appendix~\ref{app:pf} derives both sign cancellations.

\section{Exact Fourier product}\label{sec:product}
For the antiperiodic Fourier modes, set $u_m=(m+1/2)/n$ and $v_m=u_m-1/2$ for $m=0,\ldots,n-1$.
We write $\epsilon_n=n-2\lfloor n/2\rfloor$ for the parity of $n$.
For $0<x<1$, any positive integer $n$, and any complex $\lambda$, the Pfaffian in Eq.~\eqref{eq:pf} has the product representation
\begin{equation}
    G_n(\lambda,x)=(1+\lambda)^{\epsilon_n}
    \prod_{v_m>0}\bigl(1+2d_m\lambda+\lambda^2\bigr),
    \qquad d_m=\frac{\cos[(2\delta-\pi)v_m]}{\cos(\pi v_m)} .
    \label{eq:polynomial}
\end{equation}

To derive Eq.~\eqref{eq:polynomial}, we group the sites into cells $(w_j^-,w_j^+)$.
For each choice of species, the chord length depends only on the separation of the cells.
When the cell separation wraps across the boundary between cells $n-1$ and $0$, the two cells reverse order.
The $2\times2$ blocks of $J$ and $K$ are therefore antiperiodic in the separation (Appendix~\ref{app:pf}).
The waves $e^{2\pi\ii u_m j}$ satisfy $e^{2\pi\ii u_m n}=-1$ and bring $J+\lambda K$ to block diagonal form with blocks
\begin{equation}
    B_m(\lambda)=
    \begin{pmatrix}
        c_m & h_m+\lambda k_m\\
        -\bar h_m-\lambda\bar k_m & c_m
    \end{pmatrix},
    \qquad c_m=\ii\cot(\pi u_m),\quad h_m=1+c_m,\quad
    k_m=e^{-2\ii\delta v_m}.
    \label{eq:blocks}
\end{equation}
The transform of $K$ follows from the finite sum in Eq.~\eqref{eq:fourier}.
Since the two real antisymmetric matrices are transformed separately, the lower-left entry is $-\bar h_m-\lambda\bar k_m$ even for complex $\lambda$.

Writing $h_m=e^{-\ii\pi v_m}/\cos(\pi v_m)$ gives $h_m\bar k_m+\bar h_m k_m=2d_m$.
Using $c_m^2+|h_m|^2=|k_m|^2=1$, we multiply the block determinants to obtain
\begin{equation}
    G_n(\lambda,x)^2=\det(J+\lambda K)
    =\prod_{m=0}^{n-1}(1+2d_m\lambda+\lambda^2).
    \label{eq:blockdet}
\end{equation}
The modes $m$ and $n-1-m$ give the same factor.
For odd $n$ the remaining mode has $v_m=0$ and contributes $(1+\lambda)^2$.
The two sides of Eq.~\eqref{eq:polynomial} are polynomials in $\lambda$ with the same square and constant term one, so they agree identically.

At unit fugacity the sum-to-product identity for cosines gives the spin scaling function
\begin{equation}
    \calF_n(x)=\prod_{m=0}^{n-1}
    \left[\frac{\cos(\delta v_m)\cos((\pi-\delta)v_m)}
    {\cos(\pi v_m)}\right]^{1/2},
    \label{eq:product}
\end{equation}
with positive square roots.
This agrees term by term with the product in Ref.~\cite{Cordova:2026fwt} upon identifying its $\mu$ and $r_m$ with $1-\delta/\pi$ and $u_m$, respectively.

The coefficients in Eq.~\eqref{eq:polynomial} obey the complement symmetry $\calF_{n,r}=\calF_{n,n-r}$~\cite{Grava:2021yjp}.
Each factor is invariant under $x\leftrightarrow1-x$.
For $n=2$ the product reads
\begin{equation}
    G_2(\lambda,x)=1+2(\sqrt{x}+\sqrt{1-x})\lambda+\lambda^2.
\end{equation}
At $\lambda=1$, dividing by four recovers the known second R\'enyi scaling function~\cite{Furukawa:2008uk,Fagotti:2010yr,Fagotti:2011ij}.
As $x\to0$ or $1$ at fixed $n$, $d_m\to1$, so $G_n\to(1+\lambda)^n$.

\paragraph{Pair number and spin structures.}
In the hyperelliptic description of Ref.~\cite{Grava:2021yjp}, each spin structure with a nonvanishing theta constant corresponds to an unordered partition of the $2n$ branch points into two sets of size $n$.
Starting from the partition into minus and plus sublattices, we exchange $r$ minus sites with $r$ plus sites.
Exchanging the complementary $n-r$ sites instead gives the same unordered partition, so a spin structure fixes the pair $\{r,n-r\}$.
The two choices give equal absolute minors by the complementary Vandermonde identity derived in Appendix~\ref{app:pf}.
Their combined fugacity factor is therefore $\lambda^r+\lambda^{n-r}$, including $2\lambda^{n/2}$ when $2r=n$.

For $\lambda>0$, dividing each configuration weight in Eq.~\eqref{eq:minors} by $G_n$ defines a probability distribution.
The mean number of pairs is $\langle r\rangle_\lambda=\lambda\partial_\lambda\log G_n$.
At unit fugacity, complement symmetry fixes the mean to $n/2$.
The variance follows from Eq.~\eqref{eq:polynomial},
\begin{equation}
    V_n(x)=\left\langle(r-n/2)^2\right\rangle_1
    =\left.(\lambda\partial_\lambda)^2\log G_n\right|_{\lambda=1}
    =\frac{\epsilon_n}{4}+\sum_{v_m>0}\frac{1}{1+d_m}.
    \label{eq:fluctuations}
\end{equation}
For $n>1$ the variance tends to $n/4$ at either endpoint and is smallest at $x=1/2$, where each $d_m$ is largest.

\paragraph{Half a sublattice spacing.}
At $x=1/2$ the two sublattices are shifted by half a sublattice spacing, and $d_m=\sec(\pi v_m)$.
For even $n$ we obtain
\begin{equation}
    G_n(\lambda,1/2)=\prod_{j=1}^{n/2}
    \left[1+2\lambda\sec\frac{\pi(2j-1)}{2n}+\lambda^2\right].
    \label{eq:prior}
\end{equation}
This agrees with the product in Ref.~\cite{Khasseh:2026dln} upon setting $L=n$, $u=\lambda$, and $2\alpha=1$.
For even $n$ and this displacement, Eq.~\eqref{eq:fluctuations} also reproduces the variance at unit fugacity obtained there.
The $4n\times4n$ Pfaffian representation of the same sum in that work also holds for odd $n$.
At unit fugacity one recovers the all-minor sum of Ref.~\cite{Trino:2025inf}.
For related Fourier products in the XY chain, see Ref.~\cite{Khasseh:2026spz}.
At this shift $r$ also has an interpretation in the critical Ising ground state, where a balanced Majorana monomial of degree $2r$ corresponds to $r$ pairs~\cite{Khasseh:2026dln}.

\paragraph{An auxiliary Gaussian system.}
For any cross ratio and $0\leq\lambda\leq1$, $G_n$ is a sum of absolute Majorana correlators in an auxiliary Gaussian system.
The Fourier blocks of $K$ have off-diagonal entries $k_m,-\bar k_m$ and zero diagonal, so $|k_m|=1$ gives $K^2=-\bbI_{2n}$.
Introduce $2n$ Majorana operators with $\{\gamma_j,\gamma_k\}=2\delta_{jk}$ and the Hamiltonian $H_K=-\ii\gamma^{\mathsf T}K\gamma/4$.
An orthogonal transformation brings $K$ to a direct sum of $n$ antisymmetric $2\times2$ blocks with upper-right entry one.
Each corresponding fermionic mode contributes $\pm1/2$ to the energy.
At inverse temperature $\beta\geq0$ the Gibbs covariance is
\begin{equation}
    \frac{\ii}{2}\langle[\gamma_j,\gamma_k]\rangle_\beta
    =\lambda K_{jk},\qquad \lambda=\tanh(\beta/2).
    \label{eq:auxiliary}
\end{equation}
The limit $\beta\to\infty$ gives $\lambda=1$.

For the product $\gamma_S$ of $2r$ Majorana operators in increasing site order, Wick's theorem~\cite{Bravyi:2004bud} gives $|\langle\gamma_S\rangle_\beta|=\lambda^r\Pf K_S$, since $\Pf K_S\geq0$ by Sec.~\ref{sec:observable}.
Odd correlators vanish.
Thus $G_n=\sum_S|\langle\gamma_S\rangle_\beta|$ in the site basis, where $S$ runs over all subsets, including the empty set.
In the canonical basis each mode contributes a factor of $1+\lambda$, giving $(1+\lambda)^n$.
The sum of absolute correlators can therefore depend on the basis even though the spectrum of $H_K$ is independent of $x$.
For $\lambda>1$, $\lambda K$ is no longer a physical covariance matrix, but complement symmetry gives $G_n(\lambda,x)=\lambda^nG_n(1/\lambda,x)$.

\section{Analytic continuation and the von Neumann limit}\label{sec:continuation}
For the replica limit we fix $0<x<1$ and real $\lambda\geq0$.
We normalize by the product of the $n$ single-copy weights $G_1=1+\lambda$,
\begin{equation}
    Z_\lambda(n,x)=\frac{G_n(\lambda,x)}{(1+\lambda)^n},\qquad
    Z_\lambda(1,x)=\lim_{x\searrow0}Z_\lambda(n,x)=1,\qquad Z_1(n,x)=\calF_n(x).
    \label{eq:normalized}
\end{equation}
For $0\leq\lambda\leq1$, $Z_\lambda$ is the ratio of the sums of absolute Majorana correlators in the site and canonical bases.
At $\lambda=0$ only the empty configuration contributes, so $Z_0(n,x)=1$ for every positive integer $n$.
We take the constant continuation $Z_0(z,x)=1$, whose logarithmic derivative vanishes.
In the remainder of this section $\lambda>0$.

\subsection{Unit fugacity}
\label{sec:binet}
At $\lambda=1$ we can continue the two cosine factors in the numerator of Eq.~\eqref{eq:product} separately.
Write $b=\delta/\pi$.
For $0<b<1$ and $|w|\leq1/2$, Euler's cosine product gives
\begin{equation}
    \log\cos(\pi b w)=-\int_0^\infty\frac{\cosh(bwt)-1}{t\sinh(t/2)}\,\dd t .
\end{equation}
Summing over the modes gives $\sum_{m=0}^{n-1}\cosh(bv_mt)=\sinh(bt/2)/\sinh(bt/(2n))$.
Replacing $n$ by $z$ in the closed form of this sum gives the Binet integral $L_b(z)$.
The coefficients $A_b$ and $a_x$ determine the leading growth at large $|z|$,
\begin{align}
    L_b(z)&=-\int_0^\infty
    \frac{\sinh(bt/2)/\sinh(bt/(2z))-z}{t\sinh(t/2)}\,\dd t ,
    \label{eq:Binet}\\
    A_b&=\int_0^\infty
    \frac{\sinh(bt/2)/(bt/2)-1}{t\sinh(t/2)}\,\dd t,\qquad
    a_x=\frac12(\log2-A_b-A_{1-b}).
    \label{eq:type}
\end{align}

Thus $L_b(n)=\sum_m\log\cos(\pi b v_m)$.
Evaluating the factorization of $X^n+1$ at $X=1$ gives the denominator product $\prod_m\cos(\pi v_m)=2^{1-n}$.
We obtain the continuation
\begin{equation}
    \calF(z,x)=\exp\!\left\{\frac12[(z-1)\log2+L_b(z)+L_{1-b}(z)]\right\}.
    \label{eq:unit-cont}
\end{equation}

For $\Re z>0$ we have $\Re(1/z)>0$, so $\sinh(bt/(2z))$ never vanishes for $t>0$.
The numerator in Eq.~\eqref{eq:Binet} is $O(t^2)$ at the origin and the integrand decays exponentially at infinity, locally uniformly in $z$.
It follows that $\calF(z,x)$ is holomorphic for $\Re z>0$.
Appendix~\ref{app:bounds} shows that $L_b(z)=-zA_b+O_{\sigma,b}(|z|^{-1})$ as $|z|\to\infty$ on $\Re z\geq\sigma>0$.
Thus $e^{-a_xz}\calF(z,x)$ is bounded on each such half-plane.
The Blaschke condition then fixes $\calF$ uniquely among holomorphic interpolations obeying this bound (Appendix~\ref{app:bounds}).
Growth bounds also enter the continuation of the short-interval expansion~\cite{Calabrese:2010he} and of even moments for the negativity~\cite{Cordova:2026nlt}.

Taking the logarithmic derivative at $z=1$ and setting $u=t/2$ gives the spin correction to the mutual information,
\begin{equation}
    f(x)=\left.\partial_z\log\calF(z,x)\right|_{z=1}
    =\frac{\log 2}{2}-\frac12\int_0^\infty
    \frac{bu\coth(bu)+(1-b)u\coth((1-b)u)-2}{u\sinh u}\,\dd u .
    \label{eq:unit-slope}
\end{equation}

\subsection{General fugacity}
Away from $\lambda=1$, the Fourier factors no longer have the form used in Eq.~\eqref{eq:product}.
We extend the midpoint Abel--Plana method of Ref.~\cite{Cordova:2026fwt} to the normalized generating function at fixed fugacity.
Put $a=2b-1$ and $p=2\lambda/(1+\lambda)^2$.
Thus $|a|<1$ and $0<p\leq1/2$.
After division by $(1+\lambda)^2$, each factor in Eq.~\eqref{eq:blockdet} is $D_\lambda(v_m)/\cos(\pi v_m)$, where
\begin{equation}
    D_\lambda(w)=(1-p)\cos(\pi w)+p\cos(\pi a w),
    \qquad \mathfrak h_\lambda(w)=\log D_\lambda(w).
    \label{eq:mixture}
\end{equation}

On the closed strip $|\Re w|\leq1/2$, the first cosine has nonnegative real part and the second has strictly positive real part, so $\Re D_\lambda(w)>0$.
The principal logarithm $\mathfrak h_\lambda$ is therefore holomorphic in a neighborhood of each point of the closed strip.
The function $\mathfrak h_\lambda$ is even and has a double zero at the origin.
Since $|a|<1$, the first cosine dominates uniformly across the strip as $|\Im w|\to\infty$, so $\mathfrak h_\lambda(w)$ grows at most linearly.

Using the denominator product from Sec.~\ref{sec:binet}, we rewrite Eq.~\eqref{eq:normalized} for integer $n\geq1$ as
\begin{equation}
    \log Z_\lambda(n,x)=\frac{n-1}{2}\log2+\frac12\sum_{m=0}^{n-1}\mathfrak h_\lambda(v_m).
    \label{eq:logsum}
\end{equation}
The midpoint Abel--Plana formula derived in Appendix~\ref{app:bounds} splits the sum into an integral over $[-1/2,1/2]$ and a boundary term on $\Re w=1/2$.
We write the boundary phase and the coefficient of the linear term as
\begin{equation}
    \theta_\lambda(t)=\frac{\pi}{2}+\Im \mathfrak h_\lambda(1/2+\ii t/\pi),
    \qquad \mathcal A_\lambda=\frac{\log2}{2}+\frac12\int_{-1/2}^{1/2}\mathfrak h_\lambda(u)\,\dd u .
    \label{eq:phase}
\end{equation}

Replacing $n$ by $z$ in the resulting integral representation gives the continuation to $\Re z>0$,
\begin{equation}
    Z_\lambda(z,x)=e^{\ell_\lambda(z)},\qquad
    \ell_\lambda(z)=\mathcal A_\lambda z-\frac{2z}{\pi}\int_0^\infty
    \frac{\theta_\lambda(t)}{e^{2zt}+1}\,\dd t .
    \label{eq:analytic}
\end{equation}
At $z=n$, the midpoint formula gives $\ell_\lambda(n)=\log Z_\lambda(n,x)$ by Eq.~\eqref{eq:logsum}.
Since $\theta_\lambda$ is bounded, the integral and its $z$ derivatives converge locally uniformly for $\Re z>0$.
Hence $Z_\lambda(z,x)$ is holomorphic there.

Appendix~\ref{app:bounds} shows that $\ell_\lambda(z)-\mathcal A_\lambda z$ is bounded on every half-plane $\Re z\geq\sigma>0$.
It follows that $\mathcal A_\lambda=\lim_{n\to\infty}n^{-1}\log Z_\lambda(n,x)$.
The same estimate bounds $e^{-\mathcal A_\lambda z}Z_\lambda(z,x)$ on each such half-plane.
By the Blaschke condition, $Z_\lambda$ is the unique holomorphic interpolation of the integer values in Eq.~\eqref{eq:normalized} that satisfies this bound.

At $\lambda=1$ we have $D_1(w)=\cos(\pi b w)\cos(\pi(1-b)w)$.
Integrating the Euler representation of $\log\cos(\pi b w)$ over $-1/2\leq w\leq1/2$ gives $-A_b$.
Applying the same identity to $1-b$ yields $\mathcal A_1=a_x$.
Uniqueness then gives $Z_1(z,x)=\calF(z,x)$ throughout the right half-plane.

\subsection{The replica derivative}
For $\lambda>0$ we eliminate $\mathcal A_\lambda$ using $\ell_\lambda(1)=0$ and differentiate Eq.~\eqref{eq:analytic} to obtain
\begin{equation}
    f_\lambda(x)=\lim_{z\to1}\frac{\log Z_\lambda(z,x)}{z-1}
    =\frac1\pi\int_0^\infty\frac{t\,\theta_\lambda(t)}{\cosh^2t}\,\dd t .
    \label{eq:phase-derivative}
\end{equation}
The contour deformation in Appendix~\ref{app:bounds} eliminates the phase and gives
\begin{equation}
    f_\lambda(x)=-\frac12\int_0^\infty
    \frac{\log\!\left[1-p+p\cosh(at)/\cosh t\right]}{\sinh^2t}\,\dd t .
    \label{eq:derivative}
\end{equation}
The integrand in Eq.~\eqref{eq:derivative}, including the factor $-1/2$, tends to $p(1-a^2)/4$ at the origin and decays exponentially at infinity.

Equation~\eqref{eq:derivative} implies the symmetries and bounds
\begin{equation}
    f_\lambda(x)=f_{1/\lambda}(x)=f_\lambda(1-x),\qquad
    0<f_\lambda(x)\leq f_1(x).
\end{equation}
For $t>0$, $\cosh(at)<\cosh t$.
The logarithm in Eq.~\eqref{eq:derivative} decreases strictly with $p$, so $f_\lambda(x)$ increases strictly with $p$.
Only $\lambda=1$ gives $p=1/2$ and hence the maximum.

At $x=1/2$, set $k=(1-\lambda)/(1+\lambda)$ and substitute $u=\tanh(t/2)$.
Integrating by parts gives
\begin{align}
    f_\lambda(1/2)
    &=\frac14\int_0^1(u^{-2}-1)\log\frac{1+u^2}{1+k^2u^2}\,\dd u \nonumber\\
    &=\frac12\left[\log\frac{1+k^2}{2}+(k^{-1}-k)\arctan k\right].
    \label{eq:half}
\end{align}
Taking $k\to0$ gives $f_1(1/2)=(1-\log2)/2$.

For widely separated intervals we find
\begin{equation}
    f_\lambda(x)=\frac{\pi\lambda}{2(1+\lambda)^2}\sqrt{x}+O(x),\qquad x\searrow0.
    \label{eq:ope}
\end{equation}
We obtain this expansion by retaining the term linear in $1-a=4\sqrt{x}/\pi+O(x^{3/2})$ in Eq.~\eqref{eq:derivative}.
Its coefficient follows from $\int_0^\infty t\tanh t\,\dd t/\sinh^2t=\pi^2/8$.
Since the argument of the logarithm is bounded below by $1-p\geq1/2$, the second derivative of the integrand with respect to $a$ is bounded by a constant times $t^2/\sinh^2t$.
At unit fugacity the coefficient $\pi/8$ agrees with the contribution of the two lightest vertex primaries of scaling dimension $1/4$~\cite{Calabrese:2010he} and with the endpoint expansion of Ref.~\cite{Shachar:2026mjv}.
By symmetry, replacing $x$ by $1-x$ gives the expansion as the two intervals approach each other.

\section{Spin mutual information}\label{sec:spin}
At unit fugacity $f_1(x)=f(x)$ by the equality of the two continuations.
The argument of the logarithm in Eq.~\eqref{eq:derivative} becomes $\cosh(bt)\cosh((1-b)t)/\cosh t$.
Integrating by parts with the primitive $1-\coth t$ of $1/\sinh^2t$ gives
\begin{equation}
    f(x)=\int_0^\infty
    \frac{\tanh t-b\tanh(bt)-(1-b)\tanh((1-b)t)}
    {e^{2t}-1}\,\dd t .
    \label{eq:slope}
\end{equation}
The first term integrates to $(\log2)/2$.
With $s=2t$ and $\mu=1-b$, this expression agrees with the result of Ref.~\cite{Cordova:2026fwt}, obtained both by the replica method and directly at $n=1$ from relative entropy.

The logarithmic derivative of the geometric factor in Eq.~\eqref{eq:ratio} gives the mutual information of the massless Dirac vacuum~\cite{Casini:2005rm,Casini:2009vk}.
Adding this term to $f(x)$ gives the continuum spin mutual information
\begin{equation}
    I(x)=-\frac13\log(1-x)+f(x),\qquad
    I(1/2)=\frac12-\frac{\log2}{6}.
    \label{eq:mi}
\end{equation}
Since $f(x)>0$ for $0<x<1$ by Eq.~\eqref{eq:derivative}, the continuum spin mutual information strictly exceeds that of the massless Dirac fermion.
For widely separated intervals, $f(x)\sim\pi\sqrt{x}/8$ and the Dirac term starts at $x/3$.

\begin{figure}[tbp]
\centering
\includegraphics[width=.98\linewidth]{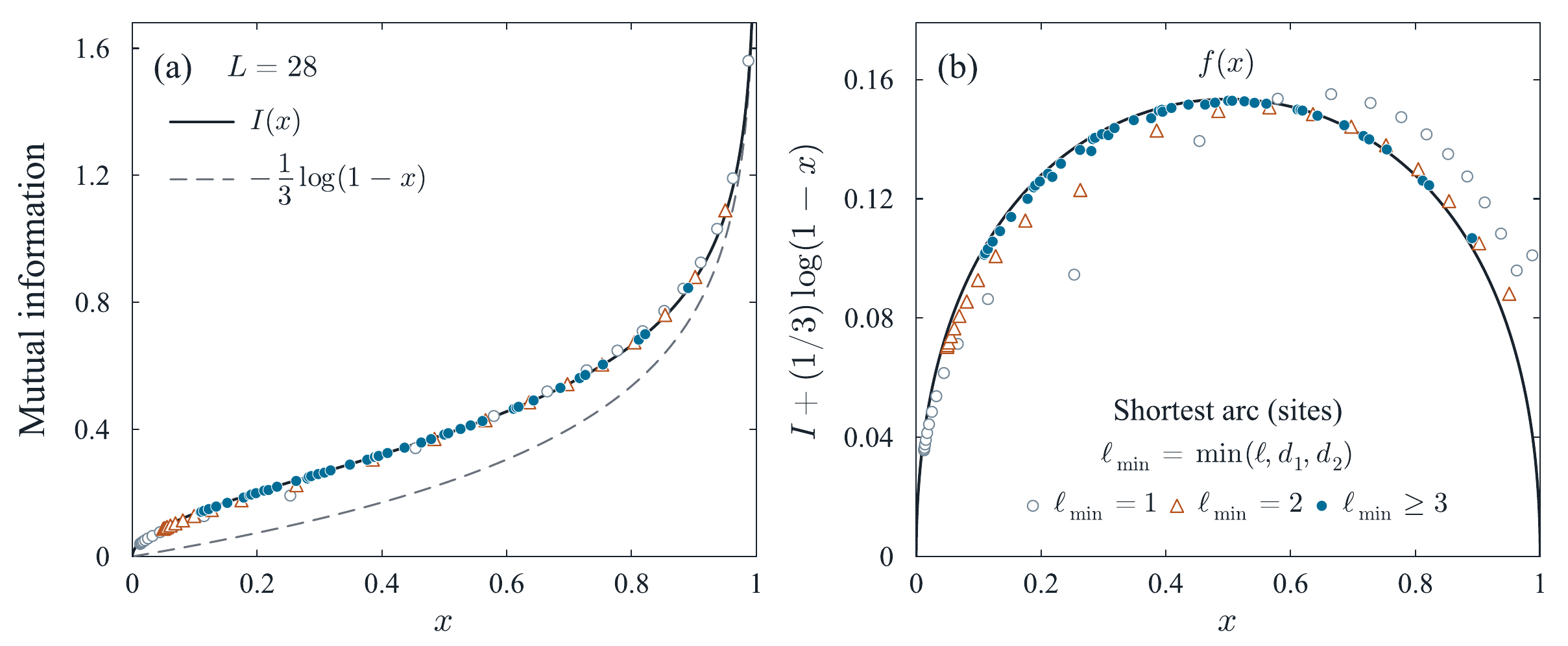}
\caption{%
Mutual information of two disjoint spin intervals on the $L=28$ XX ring.
Both panels show the same configurations $(\ell,d_1,\ell,d_2)$ with $d_1\leq d_2$, grouped by the shortest arc length $\ell_{\min}=\min(\ell,d_1,d_2)$ in sites.
(a) The points give the spin mutual information $I$ from the partial traces in Appendix~\ref{app:ring}.
The solid curve shows $I(x)$ from Eq.~\eqref{eq:mi}, and the dashed curve shows its geometric term $-(1/3)\log(1-x)$.
(b) The points show $I+(1/3)\log(1-x)$ for the same configurations.
The solid curve is $f(x)$ from Eq.~\eqref{eq:slope}.
}
\label{fig:ring}
\end{figure}

\paragraph{Lattice checks.}
We consider a half-filled periodic XX ring of $L$ sites with two intervals of length $\ell$ separated by gaps of lengths $1\leq d_1\leq d_2$, where $2\ell+d_1+d_2=L$.
The chord distances in Eq.~\eqref{eq:cross_ratio} give $x=\sin^2(\pi\ell/L)/\sin^2[\pi(\ell+d_1)/L]$.
At $L=28$ the pairs $(\ell,\ell+d_1)$ satisfy $1\leq\ell<\ell+d_1\leq14$.
The $\binom{14}{2}=91$ configurations in Fig.~\ref{fig:ring} give 91 distinct cross ratios.
The largest deviations from $I(x)$ occur when the shortest arc has length $\ell_{\min}=\min(\ell,d_1,d_2)=1$.
For the 45 configurations with $\ell_{\min}\geq3$, the maximum absolute deviation is $0.00470$.

On the infinite chain, two intervals of length two separated by two sites have cross ratio $x=2^2/4^2=1/4$.
Tracing out the middle two spins of the six-site block gives $I=0.2172$ for these short intervals.
The continuum prediction is $I(1/4)=0.2324$.

\section{Discussion}\label{sec:discussion}
Once the row and column phases are removed, the cyclic order of the sites fixes the signs of the Cauchy minors.
The $2n\times2n$ Pfaffian sums their absolute values and gives the generating polynomial~\eqref{eq:polynomial}.
For fixed $\lambda>0$, the growth bound in Sec.~\ref{sec:continuation} uniquely fixes the continuation of the normalized product.
Equation~\eqref{eq:derivative} gives its logarithmic derivative at $n=1$ as a real integral.
At unit fugacity this integral gives the spin correction $f(x)$ in Eq.~\eqref{eq:mi}.

Reference~\cite{Cordova:2026fwt} derived the unit-fugacity product~\eqref{eq:product} by combining two parity averages, each evaluated using a rank-one perturbation of a fermion correlation matrix.
Here the same product follows by setting $\lambda=1$ after the Pfaffian resummation and Fourier transform.
Euler's cosine product then gives the Binet representation~\eqref{eq:unit-cont}.
For general positive fugacity we extend the midpoint Abel--Plana method of Ref.~\cite{Cordova:2026fwt}.

A natural extension is the von Neumann limit of the tripartite R\'enyi multi-entropy of the two intervals and their complement~\cite{Gadde:2022cqi,Penington:2022dhr}.
For the compact boson, Ref.~\cite{Tasuki:2026hti} gives the corresponding four-point ratio $\calR_n^{(3)}(x,x)$ at integer $n\geq2$, where the two cross ratios coincide at equal time.
Our result enters the genuine tripartite R\'enyi multi-entropy defined there, whose bipartite subtraction contributes $+\log\calR_n(x)/[2(n-1)]$ in the conventions of that work and therefore tends to $I(x)/2$ as $n\to1$.
The remaining problem is to determine the logarithmic derivative of $\calR_n^{(3)}(x,x)$ at $n=1$.

The two sewings shift replicas along independent directions of an $n\times n$ array and give a surface of genus $(n-1)^2$.
For $n\geq3$ this surface is nonhyperelliptic, so the construction underlying Eq.~\eqref{eq:minors} does not apply directly.
A first step would be to express the tripartite spin-structure sum at the XX radius in terms of minors whose signs can be determined.

\begin{acknowledgments}
The author is grateful to Ung Nguyen and Tadashi Takayanagi for helpful discussions.
This work benefited from the use of ChatGPT and Codex (GPT-6 Astra, OpenAI) to search the literature, cross-check calculations, develop and verify code, and improve the clarity of the manuscript.
The author takes full responsibility for the content of this paper.
The author is supported by Grant-in-Aid for JSPS Fellows, Grant No.~25KJ1455.
\end{acknowledgments}

\appendix
\section{Signs and the finite Fourier transform}
\label{app:pf}
For a balanced subset $S$ of $2r$ ordered points, choose the pole of the stereographic projection at $\theta_0=-\pi/n$, in the gap between $w_{n-1}^+$ and $w_0^-$.
Lifting the angles to $(\theta_0,\theta_0+2\pi)$, we obtain an increasing real coordinate $s(\alpha)=-\cot[(\alpha-\theta_0)/2]$ with
\begin{equation*}
    s(\beta)-s(\alpha)=
    \frac{\sin[(\beta-\alpha)/2]}
    {\sin[(\alpha-\theta_0)/2]\sin[(\beta-\theta_0)/2]} .
\end{equation*}
Both factors in the denominator are positive.
In $e^{\ii\alpha}-e^{\ii\beta}=2\ii e^{\ii(\alpha+\beta)/2}\sin[(\alpha-\beta)/2]$, the complex phase factors separate by row and column.
Removing them preserves the absolute minor and leaves a real matrix.

Denote the coordinates of the selected minus and plus sites by $X_i$ and $Y_j$, respectively, in increasing order within each species.
Grouping the minus sites before the plus sites requires $Q$ adjacent transpositions, where $Q$ counts the pairs with $Y_j<X_i$.
For $Y_j<X_i$ the entry in the reordered upper-right block is negative by antisymmetry.
By the chord identity above, the upper-right block is $C_{ij}=1/(Y_j-X_i)$ up to positive row and column factors.
Omitting these factors for the moment, the block Pfaffian is $(-1)^{r(r-1)/2}\det C$.
In the Cauchy determinant formula the numerator has sign $(-1)^{r(r-1)/2}$ and the denominator has sign $(-1)^Q$.
The numerator sign cancels the block Pfaffian sign, and the denominator sign cancels the permutation sign.
Restoring the positive factors gives $\Pf K_S=|\det U_{\bm{i},\bm{j}}|$.

For an unbalanced subset of even size, every perfect matching pairs at least two sites of the same species.
The corresponding entry of $K$ vanishes, so $\Pf K_S=0$.

Expanding $\Pf J_{S^c}$ along the first row gives an alternating sum of an odd number of smaller Pfaffians.
Starting with $\Pf J_\emptyset=1$, induction gives $\Pf J_{S^c}=1$ for every even $S$.
In the expansion of $\Pf(J+\lambda K)$, moving the indices $s_1<\cdots<s_{2r}$ of $S$ to the front contributes the shuffle sign
\begin{equation}
    (-1)^{\sum_{a=1}^{2r}s_a-r(2r-1)}
\end{equation}
in zero-based indexing.
A balanced subset contains exactly $r$ odd indices, and $r(2r-1)\equiv r\pmod 2$, so the sign is positive.
The $r$ factors from $\lambda K$ supply $\lambda^r$, proving Eq.~\eqref{eq:pf}.

The $2\times2$ block in row $j$ and column $k$ of either $J$ or $K$ depends only on $d=k-j$.
Denote it by $M_d$.
For $1\leq d<n$ we have $M_{n-d}=M_d^{\mathsf T}$.
For $J$ both blocks have all entries equal to one.
For $K$ it follows from the chord identity $|w_0^\sigma-w_{n-d}^\tau|=|w_0^\tau-w_d^\sigma|$ for $\sigma,\tau\in\{-,+\}$.
Antisymmetry then gives $M_{d-n}=-M_{n-d}^{\mathsf T}=-M_d$.
Since $e^{2\pi\ii u_m n}=-1$, the product $M_d e^{2\pi\ii u_m d}$ is periodic in $d$ with period $n$.
We may therefore evaluate the transform using just the first block row.
For $J$ each diagonal entry of the Fourier block is $\sum_{j=1}^{n-1}e^{2\pi\ii u_m j}=\ii\cot(\pi u_m)$.
The upper-right entry has an additional contribution of one from the same cell.

For $K$, the chord length between $w_0^-$ and $w_j^+$ is $2\sin[(\pi j+\delta)/n]$, so the upper-right entry in Eq.~\eqref{eq:blocks} follows from
\begin{equation}
    \frac{\sin\delta}{n}\sum_{j=0}^{n-1}
    \frac{e^{\ii\pi(2m+1)j/n}}{\sin[(\pi j+\delta)/n]}
    =e^{\ii\delta[1-(2m+1)/n]} .
    \label{eq:fourier}
\end{equation}
Setting $\omega=e^{2\pi\ii/n}$ and $\xi=e^{2\ii\delta/n}$, we write
\begin{equation*}
    \frac{1}{\sin[(\pi j+\delta)/n]}
    =\frac{-2\ii e^{\ii\delta/n}e^{\ii\pi j/n}}{1-\xi\omega^j} .
\end{equation*}
The remaining sum is
\begin{equation*}
    \sum_{j=0}^{n-1}\frac{\omega^{(m+1)j}}{1-\xi\omega^j}
    =\frac{n \xi^{n-m-1}}{1-\xi^n}.
\end{equation*}
This identity follows by summing a geometric series for $|\xi|<1$ and continuing the resulting rational function to $\xi^n=e^{2\ii\delta}\ne1$.
Since $J$ and $K$ are real and antisymmetric, their unitary Fourier transforms are separately skew-Hermitian.
The lower-left entry of the combined block is therefore $-\bar h_m-\lambda\bar k_m$, with no conjugation of $\lambda$.

The Vandermonde representation of Ref.~\cite{Grava:2021yjp} explains the equality of the absolute minors for complementary choices in Sec.~\ref{sec:product}.
For a subset $T$ of the branch-point indices $\{0,\ldots,2n-1\}$, write $|\Delta(T)|=\prod_{i<j,\ i,j\in T}|w_i-w_j|$.
The points in Eq.~\eqref{eq:points} are the roots of $P(X)=X^{2n}-2\cos\delta\,X^n+1$.
Each root satisfies $|P'(w_i)|=2n\sin\delta$.
Multiplying these identities over $T$ and over $T^c$ for $|T|=n$ gives $|\Delta(T)|=|\Delta(T^c)|$, since the cross terms coincide.
Start with the minus sublattice, replace the sites $\bm{i}$ by the plus sites $\bm{j}$, and let $T$ index the resulting set.
The original Vandermonde product is $n^{n/2}$.
The Cauchy determinant formula then gives $|\Delta(T)|/n^{n/2}=|\det U_{\bm{i},\bm{j}}|$.
With $|\Delta(T)|=|\Delta(T^c)|$, the expression in Ref.~\cite{Grava:2021yjp} reduces at the XX radius to a sum of $|\Delta(T)|$ over unordered partitions $\{T,T^c\}$ with prefactor $2^{1-n}n^{-n/2}$.
Summing over all $n$-element subsets counts each partition twice and gives
\begin{equation}
    \calF_n=2^{-n}n^{-n/2}\sum_{|T|=n}\prod_{i<j,\ i,j\in T}|w_i-w_j| .
    \label{eq:vander}
\end{equation}

As a numerical check, we evaluated Eqs.~\eqref{eq:vander} and \eqref{eq:product} in double precision for $n=1,\ldots,6$ and $x=0.08,0.27,0.50,0.73,0.92$.
The absolute differences were below $2\times10^{-15}$.
For $n=2,3,4$ and $x=0.17,0.50,0.83$, we also evaluated Eq.~\eqref{eq:theta} with $|m_j|\leq7$ for each coordinate.
The values agreed with Eq.~\eqref{eq:product} to within $2\times10^{-15}$.

\section{Analytic continuation and replica derivative}
\label{app:bounds}
For $\lambda>0$, write $h=\mathfrak h_\lambda$ and let $T_n$ denote the sum of $h$ on the mesh $-1/2+k/n$ for $k=0,\ldots,n$, with half weight at each endpoint.
In the finite Abel--Plana formula~\cite[\S2.10(i)]{DLMF}, the horizontal boundary terms vanish because the kernel decays as $e^{-2\pi n y}$ at height $y$ while $h$ grows at most linearly.
Evenness and Schwarz reflection combine the two vertical boundary integrals to give
\begin{equation*}
    T_n=n\int_{-1/2}^{1/2}h(u)\,\dd u
    +\frac{4n}{\pi}\int_0^\infty
    \frac{\Im h(1/2+\ii t/\pi)}{e^{2nt}-1}\,\dd t .
\end{equation*}

Subtracting $T_n$ from $T_{2n}$ leaves precisely the midpoint sum,
\begin{equation}
    \sum_{m=0}^{n-1}h(v_m)
    =n\int_{-1/2}^{1/2}h(u)\,\dd u
    -\frac{4n}{\pi}\int_0^\infty
    \frac{\Im h(1/2+\ii t/\pi)}{e^{2nt}+1}\,\dd t .
    \label{eq:midpoint}
\end{equation}
The minus sign follows from $2/(e^{4nt}-1)-1/(e^{2nt}-1)=-1/(e^{2nt}+1)$.
Substituting $\Im h(1/2+\ii t/\pi)=\theta_\lambda(t)-\pi/2$ in Eq.~\eqref{eq:midpoint} adds $(\log2)/2$ to the first term of Eq.~\eqref{eq:logsum}.
The coefficient of $\log2$ becomes $n/2$, giving Eq.~\eqref{eq:analytic}.

\paragraph{Growth and uniqueness.}
For the Binet representation in Sec.~\ref{sec:binet}, we show that $L_b(z)=-zA_b+O_{\sigma,b}(|z|^{-1})$ as $|z|\to\infty$ on $\Re z\geq\sigma>0$.
Combining the integrals in Eqs.~\eqref{eq:Binet} and \eqref{eq:type} gives
\begin{equation*}
    L_b(z)+zA_b =
    \int_0^\infty \frac{\sinh(bt/2)}{t\sinh(t/2)}
    \frac{1-u/\sinh u}{u}\,\dd t,\qquad u=\frac{bt}{2z}.
\end{equation*}
For $t\leq|z|$ we have $|u|\leq b/2<1/2$, so $1-u/\sinh u=O(|u|^2)$.
The full integrand is then bounded by a constant times $|z|^{-1}\sinh(bt/2)/\sinh(t/2)$, which is integrable in $t$ since $0<b<1$.
For $t>|z|\geq1$ we have $|1/u|\leq2/b$ and $|\sinh u|\geq\Re u\geq bt\sigma/(2|z|^2)$.
Hence $|1/u-1/\sinh u|\leq(2/b)(1+|z|/\sigma)$.
On this tail $\sinh(bt/2)/[t\sinh(t/2)]=O_b(e^{-(1-b)t/2})$, so the integral over $t>|z|$ is $O_b((1+|z|/\sigma)e^{-(1-b)|z|/2})$ as $|z|\to\infty$.

For general fugacity, integration by parts in Eq.~\eqref{eq:analytic} with $\theta_\lambda(0)=\pi/2$ gives
\begin{equation}
    \ell_\lambda(z)-\mathcal A_\lambda z=-\frac{\log2}{2}
    -\frac1\pi\int_0^\infty\theta_\lambda'(t)\log(1+e^{-2zt})\,\dd t .
    \label{eq:bound}
\end{equation}
The phase $\theta_\lambda$ is smooth at the origin, so its derivative is bounded there.
Factoring $-\ii(1-p)\sinh t$ out of $D_\lambda(1/2+\ii t/\pi)$ gives $\theta_\lambda'(t)=O(e^{-(1-|a|)t})$ at infinity.
For $\Re z\geq\sigma>0$, the power series for the logarithm in Eq.~\eqref{eq:bound} gives $|\log(1+e^{-2zt})|\leq-\log(1-e^{-2\sigma t})$.
The right-hand side is integrable.
Thus $\ell_\lambda(z)-\mathcal A_\lambda z$ is bounded on each such half-plane, which also gives the stated limit of $n^{-1}\log Z_\lambda(n,x)$.

Let two holomorphic interpolations of the same integer values obey the stated growth bound.
Multiply their difference by $e^{-\mathcal A_\lambda z}$, with $\mathcal A_1=a_x$ at unit fugacity.
The result is bounded on $\Re z>1/2$ and vanishes at every positive integer.
The map $z\mapsto1-1/z$ takes this half-plane onto the unit disk and sends the zeros to $1-1/n$.
Since the corresponding Blaschke sum $\sum_{n=1}^\infty 1/n$ diverges, the difference vanishes identically on this half-plane~\cite[Chap.~2]{Duren} and hence throughout $\Re z>0$.

\paragraph{Replica derivative.}
To obtain Eq.~\eqref{eq:derivative}, integrate $(w-1/2)h(w)/\sin^2(\pi w)$ around the rectangle $0\leq\Re w\leq1/2$, $0\leq\Im w\leq Y$.
The double zero of $h$ makes the singularity at the origin removable.
The integral along the lower edge is real.
The upper edge contributes $O(Y^2e^{-2\pi Y})$ as $Y\to\infty$.
Taking the imaginary part of the contour integral and accounting for the opposite orientations of the vertical edges gives
\begin{equation}
    \int_0^\infty\frac{y\,\Im h(1/2+\ii y)}{\cosh^2(\pi y)}\,\dd y
    =-\frac12\int_0^\infty\frac{h(\ii y)}{\sinh^2(\pi y)}\,\dd y .
\end{equation}

Setting $t=\pi y$ and using $\int_0^\infty t\,\dd t/\cosh^2t=\log2$, we obtain
\begin{equation}
    \frac{\log2}{2} - \frac{1}{2} \int_0^\infty \frac{h(\ii t/\pi)}{\sinh^2t} \dd{t}
\end{equation}
for the right-hand side of Eq.~\eqref{eq:phase-derivative}.
Integrating by parts with the primitive $1-\coth t$ gives $\int_0^\infty\log(\cosh t)\,\dd t/\sinh^2t=\log2$, which yields Eq.~\eqref{eq:derivative}.

\section{Spin partial traces}
\label{app:ring}
We use the Hamiltonian $H=-(1/2)\sum_{j=0}^{L-1}(\sigma^x_j\sigma^x_{j+1}+\sigma^y_j\sigma^y_{j+1})$ with periodic spin indices.
For $4\mid L$ the half-filled ground state has even fermion parity, so the fermions obey antiperiodic boundary conditions.
For $j=0,\ldots,L-1$, the occupied orbitals have negative one-particle energy and are given by
\begin{equation}
    \Phi_{jk}=L^{-1/2}e^{2\pi\ii j(k+1/2)/L},\qquad
    -L/4\le k<L/4 .
\end{equation}
For occupied sites $j_1<\cdots<j_{L/2}$, the ground-state coefficient in the spin occupation basis is $\det[\Phi_{j_a k}]$ up to a common phase.
Since the occupied momenta are consecutive and centered at zero, the site-dependent phases in the Vandermonde determinant cancel.
Choosing the common phase so that the amplitudes are positive gives
\begin{equation*}
    L^{-L/4}\prod_{1\leq a<b\leq L/2}2\sin\!\left[\frac{\pi(j_b-j_a)}{L}\right].
\end{equation*}
All other particle-number sectors have zero amplitude.

For a set $X$ of spins, split each spin configuration into two bit strings, one on $X$ and one on its complement, preserving the site order within each.
Using these strings as row and column indices reshapes the amplitudes into a matrix without introducing any fermionic exchange signs.
If its singular values are $s_\alpha$, the entropy is
\begin{equation}
    S(X)=-\sum_{s_\alpha>0}s_\alpha^2\log s_\alpha^2 .
\end{equation}

For $S(A\cup B)$ we choose the smaller of $A\cup B$ and its complement as the row subsystem $X$, using purity of the ground state.
At fixed total particle number $L/2$, rows with different particle numbers in $X$ have disjoint column support.
The eigenvalues of the Gram matrix in each particle-number sector give the squared singular values.
Spin reversal gives identical spectra in the sectors with $r$ and $|X|-r$ particles in $X$.
We diagonalize only the blocks with $2r\leq|X|$, counting each spectrum twice for $2r<|X|$ and once for $2r=|X|$.
For each single interval we place the Jordan--Wigner cut at its boundary and restrict the correlation matrix of the antiperiodic fermions to the interval~\cite{Peschel:2002yqj}.

For the infinite-chain check in Sec.~\ref{sec:spin}, we first retain a contiguous block of six sites.
Particle-number conservation makes the reduced density matrix block diagonal in the occupation number of these six sites.
A nonzero matrix element contains equal numbers of creation and annihilation operators.
The Jordan--Wigner strings extending outside the block therefore cancel in pairs.
The spin and fermion density matrices thus coincide in the site-ordered occupation basis.
Since the fermion ground state is Gaussian, the six-site density matrix is determined by the correlation matrix~\cite{Peschel:2002yqj}
\begin{equation*}
    C_{ij}=\langle c_i^\dagger c_j\rangle
    =\frac{\sin[\pi(i-j)/2]}{\pi(i-j)}\quad(i\ne j),\qquad C_{ii}=\frac12 .
\end{equation*}

Since $C$ is real and symmetric, we choose a real orthogonal matrix $V$ such that $C=V\operatorname{diag}(\nu)V^{\mathsf T}$.
In the $r$-particle sector, let $\bm{i}$ and $\bm{j}$ be the increasing multi-indices of occupied sites and occupied modes, respectively.
The change of basis has entries $W_{\bm{i},\bm{j}}=\det V_{\bm{i},\bm{j}}$.
The density matrix in this sector is $W\operatorname{diag}(p_{\bm{j}})W^{\mathsf T}$, with $p_{\bm{j}}=\prod_{k\in\bm{j}}\nu_k\prod_{k\notin\bm{j}}(1-\nu_k)$.
We reassemble the sectors in the $2^6$-dimensional spin basis and trace out the two middle spins.

\bibliographystyle{apsrev4-2}
\bibliography{ref}

@article{Gadde:2022cqi,
    author = "Gadde, Abhijit and Krishna, Vineeth and Sharma, Trakshu",
    title = "{New multipartite entanglement measure and its holographic dual}",
    eprint = "2206.09723",
    archivePrefix = "arXiv",
    primaryClass = "hep-th",
    reportNumber = "TIFR/TH/22-34",
    doi = "10.1103/PhysRevD.106.126001",
    journal = "Phys. Rev. D",
    volume = "106",
    number = "12",
    pages = "126001",
    year = "2022"
}

@article{Penington:2022dhr,
    author = "Penington, Geoff and Walter, Michael and Witteveen, Freek",
    title = "{Fun with replicas: tripartitions in tensor networks and gravity}",
    eprint = "2211.16045",
    archivePrefix = "arXiv",
    primaryClass = "hep-th",
    doi = "10.1007/JHEP05(2023)008",
    journal = "{JHEP}",
    volume = "05",
    pages = "008",
    year = "2023"
}

@article{Holzhey:1994we,
    author = "Holzhey, Christoph and Larsen, Finn and Wilczek, Frank",
    title = "{Geometric and renormalized entropy in conformal field theory}",
    eprint = "hep-th/9403108",
    archivePrefix = "arXiv",
    reportNumber = "PUPT-1454, IASSNS-HEP-93-88",
    doi = "10.1016/0550-3213(94)90402-2",
    journal = "Nucl. Phys. B",
    volume = "424",
    pages = "443--467",
    year = "1994"
}

@article{Calabrese:2004eu,
    author = "Calabrese, Pasquale and Cardy, John L.",
    title = "{Entanglement entropy and quantum field theory}",
    eprint = "hep-th/0405152",
    archivePrefix = "arXiv",
    doi = "10.1088/1742-5468/2004/06/P06002",
    journal = "J. Stat. Mech.",
    volume = "0406",
    pages = "P06002",
    year = "2004"
}

@article{Calabrese:2009ez,
    author = "Calabrese, Pasquale and Cardy, John and Tonni, Erik",
    title = "{Entanglement entropy of two disjoint intervals in conformal field theory}",
    eprint = "0905.2069",
    archivePrefix = "arXiv",
    primaryClass = "hep-th",
    doi = "10.1088/1742-5468/2009/11/P11001",
    journal = "J. Stat. Mech.",
    volume = "0911",
    pages = "P11001",
    year = "2009"
}

@article{Furukawa:2008uk,
    author = "Furukawa, Shunsuke and Pasquier, Vincent and Shiraishi, Jun'ichi",
    title = "{Mutual Information and Compactification Radius in a c=1 Critical Phase in One Dimension}",
    eprint = "0809.5113",
    archivePrefix = "arXiv",
    primaryClass = "cond-mat.stat-mech",
    doi = "10.1103/PhysRevLett.102.170602",
    journal = "Phys. Rev. Lett.",
    volume = "102",
    pages = "170602",
    year = "2009"
}

@article{Calabrese:2010he,
    author = "Calabrese, Pasquale and Cardy, John and Tonni, Erik",
    title = "{Entanglement entropy of two disjoint intervals in conformal field theory II}",
    eprint = "1011.5482",
    archivePrefix = "arXiv",
    primaryClass = "hep-th",
    reportNumber = "NSF-KITP-10-152, MIT-CTP 4194",
    doi = "10.1088/1742-5468/2011/01/P01021",
    journal = "J. Stat. Mech.",
    volume = "1101",
    pages = "P01021",
    year = "2011"
}

@article{DHoker:2020bcv,
    author = "D'Hoker, Eric and Dong, Xi and Wu, Chih-Hung",
    title = "{An alternative method for extracting the von Neumann entropy from R{\'e}nyi entropies}",
    eprint = "2008.10076",
    archivePrefix = "arXiv",
    primaryClass = "hep-th",
    doi = "10.1007/JHEP01(2021)042",
    journal = "{JHEP}",
    volume = "01",
    pages = "042",
    year = "2021"
}

@article{Headrick:2012fk,
    author = "Headrick, Matthew and Lawrence, Albion and Roberts, Matthew M.",
    title = "{Bose-Fermi duality and entanglement entropies}",
    eprint = "1209.2428",
    archivePrefix = "arXiv",
    primaryClass = "hep-th",
    reportNumber = "BRX-TH-656, NSF-KITP-12-096, BRX-TH-656; NSF-KITP-12-096",
    doi = "10.1088/1742-5468/2013/02/P02022",
    journal = "J. Stat. Mech.",
    volume = "1302",
    pages = "P02022",
    year = "2013"
}

@article{Coser:2015dvp,
    author = "Coser, Andrea and Tonni, Erik and Calabrese, Pasquale",
    title = "{Spin structures and entanglement of two disjoint intervals in conformal field theories}",
    eprint = "1511.08328",
    archivePrefix = "arXiv",
    primaryClass = "cond-mat.stat-mech",
    doi = "10.1088/1742-5468/2016/05/053109",
    journal = "J. Stat. Mech.",
    volume = "1605",
    number = "5",
    pages = "053109",
    year = "2016"
}

@misc{DLMF,
    year = "2026",
    key = "{\relax DLMF}",
    title = "{\it NIST Digital Library of Mathematical Functions}",
    howpublished = "\url{https://dlmf.nist.gov/}, Release 1.2.8 of 2026-09-15",
    url = "https://dlmf.nist.gov/",
    note = "{F}.~W.~J. Olver, A.~B. {Olde Daalhuis}, D.~W. Lozier, B.~I. Schneider, R.~F. Boisvert, C.~W. Clark, B.~R. Miller, B.~V. Saunders, H.~S. Cohl, and M.~A. McClain, eds."
}

@article{Peschel:2002yqj,
    author = "Peschel, Ingo",
    title = "{Calculation of reduced density matrices from correlation functions}",
    eprint = "cond-mat/0212631",
    archivePrefix = "arXiv",
    doi = "10.1088/0305-4470/36/14/101",
    journal = "J. Phys. A",
    volume = "36",
    number = "14",
    pages = "L205",
    year = "2003"
}

@article{Jin:2003lzd,
    author = "Jin, B. -Q. and Korepin, V. E.",
    title = "{Quantum Spin Chain, Toeplitz Determinants and the Fisher{\textemdash}Hartwig Conjecture}",
    eprint = "quant-ph/0304108",
    archivePrefix = "arXiv",
    reportNumber = "YITP-SB-03-16",
    doi = "10.1023/B:JOSS.0000037230.37166.42",
    journal = "J. Statist. Phys.",
    volume = "116",
    number = "1",
    pages = "79--95",
    year = "2004"
}

@article{Fagotti:2010yr,
    author = "Fagotti, Maurizio and Calabrese, Pasquale",
    title = "{Entanglement entropy of two disjoint blocks in XY chains}",
    eprint = "1003.1110",
    archivePrefix = "arXiv",
    primaryClass = "cond-mat.stat-mech",
    doi = "10.1088/1742-5468/2010/04/P04016",
    journal = "J. Stat. Mech.",
    volume = "1004",
    pages = "P04016",
    year = "2010"
}

@article{2010EL.....8940001I,
    author = "Igl{\'o}i, Ferenc and Peschel, Ingo",
    title = "{On reduced density matrices for disjoint subsystems}",
    eprint = "0910.5671",
    archivePrefix = "arXiv",
    primaryClass = "cond-mat.stat-mech",
    doi = "10.1209/0295-5075/89/40001",
    journal = "EPL",
    volume = "89",
    number = "4",
    pages = "40001",
    year = "2010"
}

@article{Alba:2011fu,
    author = "Alba, Vincenzo and Tagliacozzo, Luca and Calabrese, Pasquale",
    title = "{Entanglement entropy of two disjoint intervals in c=1 theories}",
    eprint = "1103.3166",
    archivePrefix = "arXiv",
    primaryClass = "cond-mat.stat-mech",
    doi = "10.1088/1742-5468/2011/06/P06012",
    journal = "J. Stat. Mech.",
    volume = "1106",
    pages = "P06012",
    year = "2011"
}

@article{Ruggiero:2018hyl,
    author = "Ruggiero, Paola and Tonni, Erik and Calabrese, Pasquale",
    title = "{Entanglement entropy of two disjoint intervals and the recursion formula for conformal blocks}",
    eprint = "1805.05975",
    archivePrefix = "arXiv",
    primaryClass = "cond-mat.stat-mech",
    doi = "10.1088/1742-5468/aae5a8",
    journal = "J. Stat. Mech.",
    volume = "1811",
    number = "11",
    pages = "113101",
    year = "2018"
}

@article{DeNobili:2015dla,
    author = "De Nobili, Cristiano and Coser, Andrea and Tonni, Erik",
    title = "{Entanglement entropy and negativity of disjoint intervals in CFT: Some numerical extrapolations}",
    eprint = "1501.04311",
    archivePrefix = "arXiv",
    primaryClass = "cond-mat.stat-mech",
    doi = "10.1088/1742-5468/2015/06/P06021",
    journal = "J. Stat. Mech.",
    volume = "1506",
    number = "6",
    pages = "P06021",
    year = "2015"
}

@misc{Raj:2026ewi,
    author = "Raj, Ayush and Vijay, Akash and Jiang, Hong-Chen and Nie, Laimei",
    title = "{R{\'e}nyi Phase Transitions and Analytic Continuation to the von Neumann Entropy}",
    eprint = "2609.30386",
    archivePrefix = "arXiv",
    primaryClass = "quant-ph",
    month = "9",
    year = "2026"
}

@article{Grava:2021yjp,
    author = "Grava, Tamara and Kels, Andrew P. and Tonni, Erik",
    title = "{Entanglement of Two Disjoint Intervals in Conformal Field Theory and the 2D Coulomb Gas on a Lattice}",
    eprint = "2104.06994",
    archivePrefix = "arXiv",
    primaryClass = "hep-th",
    doi = "10.1103/PhysRevLett.127.141605",
    journal = "Phys. Rev. Lett.",
    volume = "127",
    number = "14",
    pages = "141605",
    year = "2021"
}

@misc{Cordova:2026fwt,
    author = "Cordova, Clay and Kim, Taeyeon and Labbedi, Badis",
    title = "{Disjoint-Interval Entanglement in the Compact Boson}",
    eprint = "2612.18706",
    archivePrefix = "arXiv",
    primaryClass = "hep-th",
    month = "12",
    year = "2026"
}

@article{Casini:2005rm,
    author = "Casini, H. and Fosco, C. D. and Huerta, M.",
    title = "{Entanglement and alpha entropies for a massive Dirac field in two dimensions}",
    eprint = "cond-mat/0505563",
    archivePrefix = "arXiv",
    doi = "10.1088/1742-5468/2005/07/P07007",
    journal = "J. Stat. Mech.",
    volume = "0507",
    pages = "P07007",
    year = "2005"
}

@article{Casini:2009vk,
    author = "Casini, H. and Huerta, M.",
    title = "{Reduced density matrix and internal dynamics for multicomponent regions}",
    eprint = "0903.5284",
    archivePrefix = "arXiv",
    primaryClass = "hep-th",
    doi = "10.1088/0264-9381/26/18/185005",
    journal = "Class. Quant. Grav.",
    volume = "26",
    pages = "185005",
    year = "2009"
}

@misc{Shachar:2026mjv,
    author = "Shachar, Tom",
    title = "{Entanglement and Charge Transfer}",
    eprint = "2611.19674",
    archivePrefix = "arXiv",
    primaryClass = "hep-th",
    month = "11",
    year = "2026"
}

@misc{Khasseh:2026dln,
    author = "Khasseh, Reyhaneh and Rajabpour, M. A.",
    title = "{Fugacity-Resolved Stabilizer Entropy in Critical Quantum Chains: Discrete Selberg Sums and Exactly Solvable R{\'e}nyi Indices}",
    eprint = "2608.06995",
    archivePrefix = "arXiv",
    primaryClass = "quant-ph",
    month = "8",
    year = "2026"
}

@article{Fagotti:2011ij,
    author = "Fagotti, Maurizio",
    title = "{New insights into the entanglement of disjoint blocks}",
    eprint = "1110.3770",
    archivePrefix = "arXiv",
    primaryClass = "cond-mat.stat-mech",
    doi = "10.1209/0295-5075/97/17007",
    journal = "EPL",
    volume = "97",
    number = "1",
    pages = "17007",
    year = "2012"
}

@misc{Cordova:2026nlt,
    author = "Cordova, Clay and Kim, Taeyeon and Labbedi, Badis",
    title = "{Exact Entanglement Negativity in the Dirac CFT}",
    eprint = "2612.18718",
    archivePrefix = "arXiv",
    primaryClass = "hep-th",
    month = "12",
    year = "2026"
}

@article{Trino:2025inf,
    author = "Ramirez Trino, E. A. and Rajabpour, M. A.",
    title = "{Equivalence of Stabilizer and Shannon R{\'e}nyi Entropies: Exact Results for Quantum Critical Chains}",
    eprint = "2509.10700",
    archivePrefix = "arXiv",
    primaryClass = "quant-ph",
    doi = "10.1103/2frt-tdg9",
    journal = "Phys. Rev. Lett.",
    volume = "137",
    number = "9",
    pages = "090403",
    year = "2026"
}

@misc{Khasseh:2026spz,
    author = "Khasseh, Reyhaneh and Ramirez Trino, E. A. and Rajabpour, M. A.",
    title = "{Universal Crossovers of Stabilizer Entropy Beyond Criticality}",
    eprint = "2606.13810",
    archivePrefix = "arXiv",
    primaryClass = "quant-ph",
    month = "6",
    year = "2026"
}

@article{Forrester:1986py,
    author = "Forrester, P. J.",
    title = "{POSITIVE AND NEGATIVE CHARGED RODS ALTERNATING ALONG A LINE: EXACT RESULTS}",
    reportNumber = "ITP-SB-86-5",
    month = "3",
    year = "1986",
    doi = "10.1007/BF01033084",
    journal = "J. Stat. Phys.",
    volume = "45",
    number = "1-2",
    pages = "153--169"
}

@article{Bravyi:2004bud,
    author = "Bravyi, Sergey",
    title = "{Lagrangian representation for fermionic linear optics}",
    eprint = "quant-ph/0404180",
    archivePrefix = "arXiv",
    doi = "10.26421/QIC5.3-3",
    journal = "Quant. Inf. Comput.",
    volume = "5",
    number = "3",
    pages = "216--238",
    year = "2005"
}

@article{Lieb_1968,
    title={A theorem on Pfaffians},
    volume={5},
    ISSN={0021-9800},
    url={http://dx.doi.org/10.1016/S0021-9800(68)80078-X},
    DOI={10.1016/s0021-9800(68)80078-x},
    number={3},
    journal={Journal of Combinatorial Theory},
    publisher={Elsevier BV},
    author={Lieb, Elliott H.},
    year={1968},
    month=Nov,
    pages={313--319}
}

@book{Duren,
    author = "Duren, Peter L.",
    title = "{Theory of $H^p$ Spaces}",
    series = "Pure and Applied Mathematics",
    volume = "38",
    publisher = "Academic Press",
    address = "New York",
    year = "1970"
}

@misc{Tasuki:2026hti,
    author = "Tasuki, Kenya",
    title = "{R{\'e}nyi multi-entropy from Riemann surfaces}",
    eprint = "2611.34715",
    archivePrefix = "arXiv",
    primaryClass = "hep-th",
    reportNumber = "YITP-26-169",
    month = "11",
    year = "2026"
}

@article{Rajabpour:2011pt,
    author = "Rajabpour, M. A. and Gliozzi, F.",
    title = "{Entanglement Entropy of Two Disjoint Intervals from Fusion Algebra of Twist Fields}",
    eprint = "1112.1225",
    archivePrefix = "arXiv",
    primaryClass = "hep-th",
    doi = "10.1088/1742-5468/2012/02/P02016",
    journal = "J. Stat. Mech.",
    volume = "1202",
    pages = "P02016",
    year = "2012"
}

\end{document}